# Timbre Uniformity Visualization for Percussion Training Using Contrastive Loss

Akinori Maeda, Masafumi Nishimura

Shizuoka University
3-5-1 Johoku, Naka-ku, Hamamatsu-shi, Shizuoka
432-8011, Japan

## Abstract

This study examines the technique of playing uniform sound in percussion fundamental techniques. Some systems have dealt with loudness, rhythm, and playing form deviations to support practice[1]. By contrast, this study focuses on timbre and expresses its uniformity through visualization. We propose a convolutional neural networks-based model using a contrastive loss[2], which reflects the human perception of air-conducted sound and discuss the difference in timbre uniformity between advanced players and beginners.

## 1. Introduction

The technique of playing uniform sounds is essential for percussionists. This technique is often dealt with in basic exercises with rubber pads. In playing uniform sounds, the sounds need to be uniform in all aspects. For a percussion instrument without a pitch, such as a rubber pad, the indicators are loudness and timbre since Pitch, loudness, and timbre are the three elements of sound. Loudness has a well-established mathematical model, and studies of percussion practice that support dealing with loudness have been conducted[1]. By contrast, timbre is a complex index that depends on human perception and it is difficult to express numerically in low dimensions. This study deals with the evaluation of timbre uniformity by computer.

A study supported playing techniques by representing the timbre of instrumental sounds as points in a two-dimensional space, one sound at a time[3]. A contact microphone that can record only the target instrument's sound without noise was used as the signal input. The findings demonstrated the effectiveness of the practice support for four saxophone playing techniques. This study applies the point representation of timbre on two dimensions to evaluate the timbre uniformity of a rubber pad. We propose a visualization that expresses timbre uniformity with a concentration of points.

Timbre uniformity visualization requires the visualization of timbre deviations for the same player, instrument, and playing technique and thus requires higher accuracy than visualization for player identification, instrument identification, or playing technique identification. In one study, visualization was performed using a variational autoencoder (VAE)[4]. In this model, learning was performed using only the sounds recorded by contact microphones. In contrast, when listening to music, individuals hear the air-conducted sound, which is very different from the sound that the model treats as input. To resolve this gap, we attempted to visualize the rubber pad tones of the contact microphone input by using a contrastive loss[2] so that the model reflects the results of humans listening to air-conducted sound.

We discuss the evaluation of how close the assessment is to human perception and how well it can distinguish differences between beginners and advanced players.

## 2. Method

The proposed method is shown in Figure 1. Two microphones, a contact microphone, and an acoustic microphone are used to record the rubber pad sounds. For the preprocessing, the sounds are normalized to limit loudness effects. We recorded the sounds used in the psychophysical experiments with the acoustic microphone. In the psychophysical experiment, subjects listen to two sounds and answered "Similar" or "Dissimilar." "Similar" indicates that the two sounds are uniform, whereas "Dissimilar" suggests that they are not. The subnetworks are trained based on a contrastive Loss, using as input the label Y obtained from a psychophysical experiment and two sounds recorded with a contact microphone. The contrastive loss $\mathcal{L}_{cl}$ is calculated by Equation (1).

$$\mathcal{L}_{cl} = (1 - Y)\frac{1}{2}D^2 + Y\frac{1}{2}(\max(0, m - D))^2 \qquad (1)$$

$Y$ is 1 for "Similar" and 0 for "Dissimilar." $D$ is the Euclidean distance between the two feature vectors output by the subnetworks. The hyperparameter $m$ controls the distance between the two feature vectors labeled "Dissimilar."

The structure of the subnetwork is a 4-layer convolutional neural networks (CNN). After each Convolution layer, a Batch Normalization layer, a ReLU, and a max pooling layer are incorporated. The output part of the subnetworks comprises a Flatten layer and a fully connected layer. The output of the subnetworks is a two-dimensional feature, which is treated as coordinates in a two-dimensional space.

## 3. Experiment

### 3.1 Recording

We recorded rubber pad sounds at a sampling rate of 44.1 kHz. The rubber pad was a YAMAHA Training Pad 8-inch TS01S, and the stick was a VIC FIRTH 5A. The sound collection microphone was an audio-technica AT2020, and the contact microphone was a KORG CM-200. The players were seven beginner percussionists and six advanced percussionists. The beginners had no percussion experience, and the advanced players are percussion majors at an art university. They are called beginners A, B, C, D, E, F, and G and advanced players A, B, C, D, E, and F. The performers were instructed to listen to BPM 100 on a metronome before playing and to perform the task of tapping a rubber pad for 1 min so that the sound would be uniform at a BPM quarter-note pace. The metronome was off during the performance so that the players could concentrate on their sounds. Beginners A, B, C, D, E, and F and advanced players A, B, C, D, E, and F performed the task once, and beginner G performed it 20 times. We used beginner G's sounds to train the model, and we used the other players' sounds for visualization evaluation.

### 3.2 Preprocessing

The pad sounds were cut into single tones and then cut at a fixed length of 1000 frames before and 3000 frames after the frame of maximum value within the single tone. We also normalized sounds to align the loudness. The basis was as follows: 10.0 dBFS for the psychophysical experiment and an RMS of 0.04 for the input to the model. As a result of this process, 125, 92, 100, 109, 107, 107, 100, 104, 108, 108, 104, 105 sounds were obtained for beginners A, B, C, D, E, and F and advanced players A, B, C, D, E, and F, respectively, and 1976 sounds were obtained for beginner G.

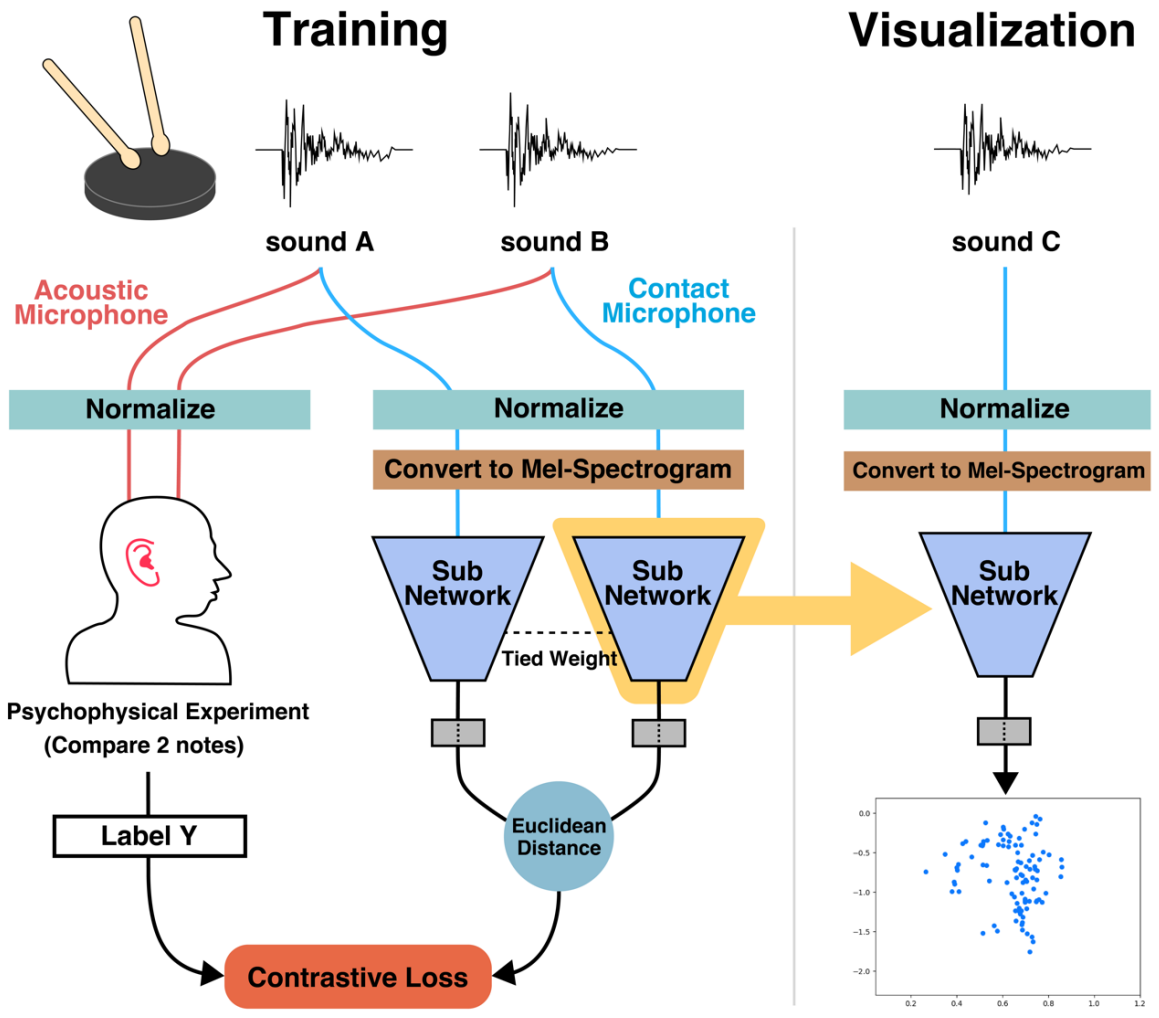

**Figure 1 Proposed Method**

### 3.3 Psychophysical Experiments

The subject of the psychophysical experiment is the first author. He has been playing percussion instruments for 14 years. He did not participate in the recording as a player. In this study, we chose one subject for the psychophysical experiment to check the validity of the proposed method by eliminating the data variation due to individual differences. We created ten groups of sounds for each of the 18 tones. The combination of all the sounds in a group is 18C2=153, which means that we can produce 153 different pairs of sounds. The subject can hear 306 other pairs of sounds because of the order in which the two sounds are presented in both directions. Because the subject hears ten groups of sounds, the total number of sound pairs is 3060. We would need 180 sounds, and a portion of the recordings of beginner G was used.

We created the experiment in Psychology, a psychophysical experiment creation tool. A cross appears in the middle of the screen as the initial screen, the cross disappears after 1 s, and the first sound is presented. Two seconds later, the second sound is presented. After three seconds, a slider and a Next button are displayed, and the user answers the binary value using both ends of the slider. A red circle appears at the location on the slider, allowing the subject to confirm their answer. After answering, the subject moves to the subsequent trial by pressing the Next button below the slider.

The psychophysical experiment was conducted in the order of practice trials and main trials: 30 practice trials and 306 main trials per group. We randomly selected the 30 pairs used in the practice trials from 306 different sound pairs. The second and subsequent groups skipped the practice trials.

Of the 1530 pairs of labels obtained from the experiment, 1003 matched the responses in the reverse order of presentation. We used the labels for these 1003 pairs as the labels for the training data.

## 3.4 Evaluation Scores

We define two evaluation scores, $Imitation$ and $Distinction$.

We define $Imitation$ by Equation (2-4). We calculate $Imitation$ using labels for 1003 pairs obtained in a psychological experiment.

$$Imitation = \frac{MD_{dis}}{MD_{sim}} \tag{2}$$

$$MD_{sim} = \frac{\sum_{i=1}^{N_{sim}} D_{sim}^{i}}{N_{sim}} \tag{3}$$

$$MD_{dis} = \frac{\sum_{j=1}^{N_{dis}} D_{dis}^{j}}{N_{dis}} \tag{4}$$

$D_{sim}^{i}$ is the Euclidean distance of the $i$th pair labeled "Similar" and $N_{sim}$ is the number of pairs labeled "Similar. " $D_{sim}^{j}$ is the Euclidean distance of the $j$th pair labeled "Dissimilar" and $N_{dis}$ is the number of pairs labeled "Dissimilar."

$Imitation$ is 1 when the mean distance between pairs labeled "Similar" equals the mean distance between pairs labeled "Dissimilar." The shorter the mean distance between pairs labeled "Similar" and the longer the mean distance between pairs labeled "Dissimilar," the larger $Imitation$ becomes. The results suggest that the larger the $Imitation > 1$ range, the more the tone visualization of the evaluated object reflects human perception.

We define Distinction by Equation (5). We calculate Distinction using the sounds of beginners A, B, C, D, E, F, and advanced players A, B, C, D, E, F, which were not used to train the model.

$$Distinction = \frac{\sum_{i=1}^{6}\left(S_1^{b_i} + S_2^{b_i}\right)}{\sum_{j=1}^{6}\left(S_1^{a_i} + S_2^{a_i}\right)} \tag{5}$$

$S_n^{b_i}$ is the standard deviation of the coordinates of the $n$th dimension of the visualization map of the $i$th beginner, and $S_n^{a_j}$ is the standard deviation of the coordinates of the $n$th dimension of the visualization map of the $j$th advanced player.

$Distinction$ is 1 when the standard deviations of the point clouds of the visualization maps of beginners and advanced players are equal. $Distinction$ increases when the standard deviation of the points of the visualization map of advanced players is smaller than that of beginners. Because we are attempting to express timbre uniformity by the concentration of points in the visualization map, the smaller the standard deviation is, the more uniform a sound should be played. Thus, a larger $Distinction > 1$ indicates that the advanced players played better than the beginners in terms of timbre uniformity. Thus, the advanced player and the beginner can be distinguished.

## 3.5 Model

This chapter explains the details of the proposed Contrastive Loss Model and the baseline VAE model. In both models, the input is a mel-spectrogram transformed from a sound recorded by a contact microphone with a window size of 1024, a frame shift of 320, and 64 mel filter banks.

### 3.4.1 Contrastive Loss model

An overview of the proposed method is presented in Chapter 3 Method. The model is trained using 1003 pairs of labels obtained from psychophysical experiments and beginner G's corresponding contact microphone sounds. Because the training data are also used to calculate the evaluation value Imitation, we trained for ten epochs with five-fold Nested Cross Validation and calculated Imitation. We calculated Distinction as defined.

### 3.4.2 VAE model

The VAE comprises an encoder and a decoder. Both the encoder and decoder were composed of a 3-layer CNN. Referring to the literature [2], we used the latent space as the visualization map with the dimensionality of the latent space set to two.

The VAE loss function consists of the sum of the reconstruction term (negative log-likelihood) and the normalization term (KL divergence). The hyperparameter $\alpha$ functions to maintain the balance between two terms. α is set to 1000000.

We trained 50 epochs with five-fold Cross Validation using 1796 sounds from beginner G, excluding the 180 sounds used in the psychophysical experiment. We calculated Imitation and Distinction as defined.

## 3.6 Result

The results of $Imitation$ and $Distinction$ are shown in Table 1. The results show that the proposed method is superior to the VAE model in both indicators. The visualization maps are shown in Figure 2.

**Table 1 Imitation and Distinction**

| Methods | Imitation | Distinction |
| --- | --- | --- |
| VAE | 1.35 | 1.12 |
| Contrastive Loss | **1.62** | **1.39** |

## 4. Discussion

Because the proposed method learns based on the results of psychophysical experiments, an expectation might be that it is closer to the results than the baseline which is self-supervised learning. However, it is interesting to note that the proposed method also has an advantage in $Distinction$ . the visualization maps by VAE follow a particular curve, whereas the map by the proposed method is widely distributed in the maps. Elements learned from the results of the psychological experiments enrich the visualization map and increase the ease of distinguishing between advanced players and beginners.

## 5. Conclusions

The proposed method is closer to human perception and visualizes the timbre of percussion sounds better, distinguishing between advanced and beginner players than the baseline.

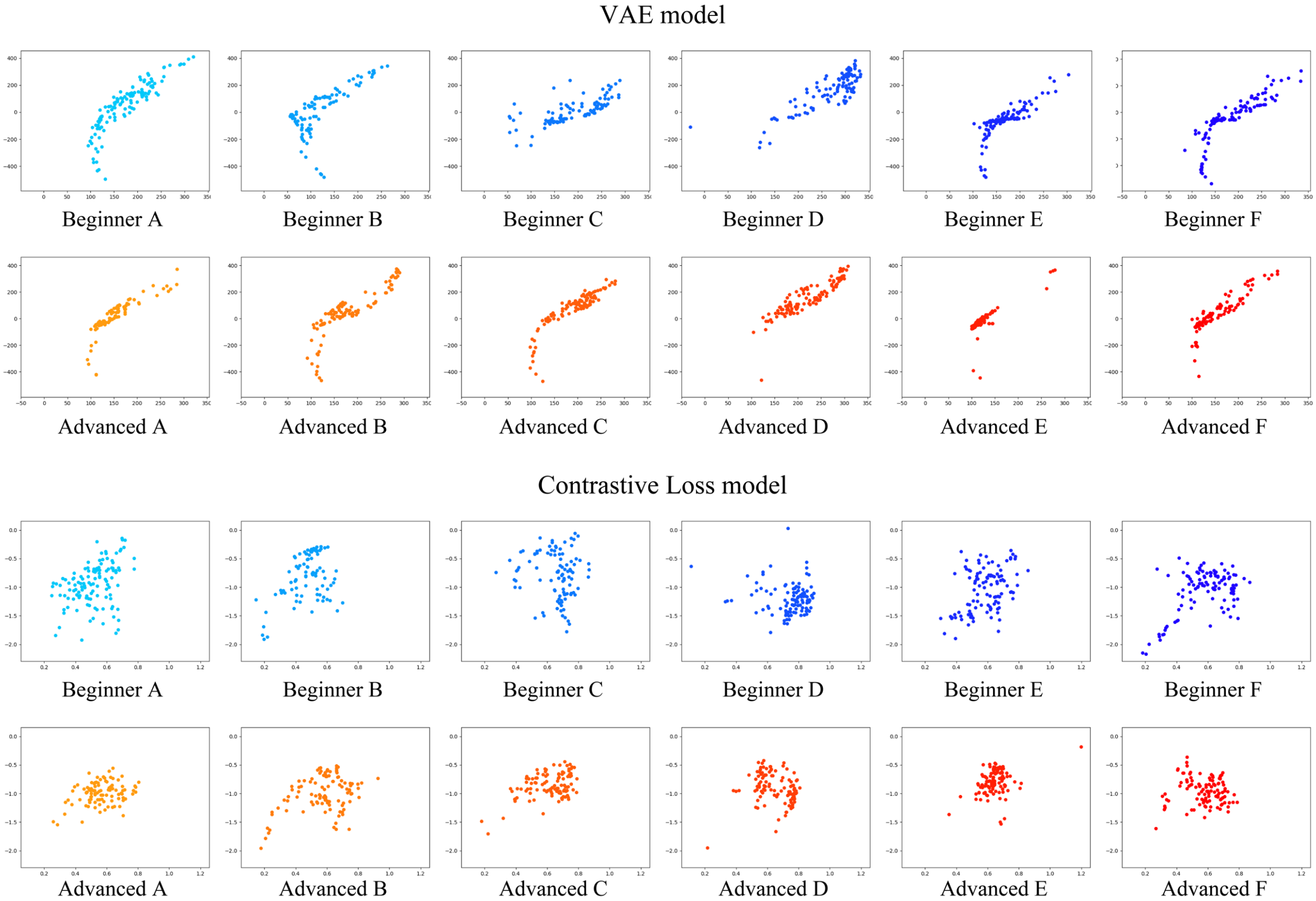

**Figure 2 Visualization maps**